\documentclass[11pt]{article}
\usepackage{arxiv}
\usepackage[T1]{fontenc}
\usepackage[utf8]{inputenc}
\usepackage{lmodern}
\usepackage{amsmath,amssymb,amsthm,mathtools}
\usepackage{booktabs,tabularx,array}
\usepackage{microtype}
\usepackage{graphicx}
\usepackage{caption}
\usepackage[round,authoryear]{natbib}
\usepackage{hyperref}
\hypersetup{colorlinks=true,linkcolor=blue!50!black,citecolor=blue!50!black,urlcolor=blue!50!black,
  pdftitle={Collapse functions, parameter redundancy and reduced reparametrization in exponentiated Kumaraswamy-G families},
  pdfauthor={P. B. C. Teixeira; A. T. de Oliveira; F. R. S. de Gusmao; R. F. Nicolette}}
\usepackage{xcolor}
\usepackage{listings}
\lstdefinestyle{rcode}{language=R,basicstyle=\ttfamily\scriptsize,breaklines=true,
  numbers=left,numberstyle=\tiny\color{gray},frame=single,showstringspaces=false,
  columns=fullflexible,keepspaces=true,keywordstyle=\color{blue!55!black},
  commentstyle=\color{green!35!black},stringstyle=\color{purple!60!black},tabsize=2}

\numberwithin{equation}{section}
\newtheorem{theorem}{Theorem}[section]
\newtheorem{prop}[theorem]{Proposition}
\newtheorem{lemma}[theorem]{Lemma}
\newtheorem{cor}[theorem]{Corollary}
\theoremstyle{definition}\newtheorem{defn}[theorem]{Definition}
\theoremstyle{remark}\newtheorem{remark}[theorem]{Remark}
\DeclareMathOperator{\rank}{rank}
\newcommand{\R}{\mathbb{R}}
\newcommand{\cF}{\mathcal{F}}
\title{Collapse functions, parameter redundancy and reduced reparametrization in exponentiated Kumaraswamy-G families}
\renewcommand{\shorttitle}{Collapse functions and identifiability}

\author{%
  {\large Pâmella Bezerra Cavalcanti Teixeira\textsuperscript{1}\quad
  Ânttony Teixeira de Oliveira\textsuperscript{2}}\\[3pt]
  {\large Felipe Ricardo Santos de Gusmão\textsuperscript{2,*}\quad
  Raquel da Fontoura Nicolette\textsuperscript{2}}\\[10pt]
  \small\textsuperscript{1}Centro de Ciências Computacionais (C3),\\
  \small Universidade Federal do Rio Grande (FURG), Rio Grande, RS, Brazil\\[2pt]
  \small\textsuperscript{2}Instituto de Matemática, Estatística e Física (IMEF),\\
  \small Universidade Federal do Rio Grande (FURG), Rio Grande, RS, Brazil\\[4pt]
  \small\textsuperscript{*}Corresponding author: \href{mailto:felipe556@gmail.com}{\texttt{felipe556@gmail.com}}}
\date{}

\begin{document}
\maketitle

\begin{abstract}
Adding parameters to generated families of distributions can create structural redundancy. We formalize this redundancy through a \emph{collapse function}, that is, a factorization of the parametric map, and we distinguish the fibers of this factorization from the full classes of statistical equivalence. For baselines of the form $\exp\{-\kappa T(x)\}$, the inner power of the exponentiated Kumaraswamy-G class is absorbed by the scale parameter; we describe the corresponding fibers, including the two-dimensional fiber of the generalized inverse Weibull distribution, whose baseline redundancy was already known. We prove that the reduced form $[1-\{1-e^{-\lambda y}\}^a]^b$, which coincides with the exponentiated generalized inverse exponential (EGIE) distribution, is globally identifiable for $a\ne1$ and loses one dimension on the singular stratum $a=1$, where the reduced Fisher information is itself singular, and we show that $a$ is the tail index of the distribution. An exact score identity makes the expected information singular in the original parametrization. For the \texttt{airquality} wind data ($n=153$), the maximum likelihood estimate is $(\widehat a,\widehat b,\widehat\lambda)=(165.09,\,0.2643,\,73.72)$, with 95\% profile likelihood interval $[33.2,\,2094.2]$ for $a$, and a parametric bootstrap calibrated under $a=1$ rejects the singular stratum. A Monte Carlo study with $16\,000$ samples shows that, near $a=1$, the estimation errors of $a$ and of the identifiable combination $b\lambda$ decrease with the sample size, whereas $b$ and $\lambda$ separately track the bounds of the numerical search.
\end{abstract}


\section{Introduction}
Identifiability requires distinct parameter values to induce distinct probability laws. Non-uniqueness cannot be remedied by increasing the sample size, because identical distributions cannot be told apart by any procedure based solely on observations from the model \citep{rothenberg1971,catchpole1997,cole2020}. In families built by generators, the introduction of powers and products can produce hidden redundancies. The phenomenon has been studied for several Kumaraswamy and exponentiated families \citep{cordeiro2011,nadarajah2012,silva2019,gusmao2021}.

Our aim is to give a verifiable functional organization of this mechanism, not to claim originality for the elementary property of composition of maps. The specific contribution lies in the explicit description of the fibers, in the distinction between redundancy of the baseline and redundancy introduced by the generator, in global identifiability results for the reduced parametrization, and in the inferential consequences of these results. The scope of the contribution should be judged against the antecedents discussed in Section~\ref{sec:literature}.

The paper is organized as follows. Section~\ref{sec:literature} delimits the contribution. Sections~\ref{sec:collapse} and~\ref{sec:absorption} define collapse functions and the power-absorption rule. Section~\ref{sec:applications} describes the fibers for the inverse baselines, and Section~\ref{sec:identification} proves identifiability of the reduced form. Section~\ref{sec:noabs} treats baselines without absorption, Section~\ref{sec:inference} the inferential consequences, and Section~\ref{sec:numerical} the empirical reanalysis and simulations.

\section{Antecedents and scope of the contribution}\label{sec:literature}
The Kumaraswamy-G family of \citet{cordeiro2011}, built on the distribution of \citet{kumaraswamy1980}, and the general results of \citet{nadarajah2012} precede the exponentiated versions of the family. The exponentiated Kumaraswamy distribution was studied by \citet{lemonte2013}, and the exponentiated Kumaraswamy-G class was developed by \citet{silva2019}, who write it as
\begin{equation}\label{eq:silva}
 F(x)=\left[1-\bigl\{1-G_0(x)^{a_S}\bigr\}^{b_S}\right]^{c_S}.
\end{equation}
We use the notation $(\rho,a,b)=(a_S,b_S,c_S)$, that is,
\begin{equation}\label{eq:ekw}
 F(x;a,b,\rho,\eta)=\left[1-\bigl\{1-G_0(x;\eta)^\rho\bigr\}^{a}\right]^{b},\qquad a,b,\rho>0.
\end{equation}
The passage from \eqref{eq:silva} to \eqref{eq:ekw} is merely a renaming of parameters, not a new family; the emphasis on $\rho$ is an analytical choice.

Several antecedents are directly relevant. First, \citet{jones2012} pointed out that the generalized inverse Weibull distribution of \citet{gusmao2011} contains a redundant parameter, and the authors replied in \citet{gusmao2012}. Second, \citet{rodrigues2016} studied the exponentiated Kumaraswamy inverse Weibull distribution, which has the usual inverse distributions as special cases. Third, \citet{tomazella2022} showed that the Lehmann type II inverse Weibull distribution is a reparametrization, free of identifiability problems, of the Kumaraswamy inverse Weibull model. Fourth, the reduced form obtained in Section~\ref{sec:identification} with $y=1/x$ is exactly the exponentiated generalized inverse exponential distribution of \citet{oguntunde2014}, a member of the exponentiated generalized class of \citet{cordeiro2013}. Finally, \citet{gusmao2017,gusmao2021} address inference and identifiability in related families.

Accordingly, we do \emph{not} claim to have discovered the non-identifiability of the generalized inverse Weibull distribution, nor do we claim the reduced distribution as new. The present formulation should be read as a systematization and extension, with identifiability proofs that we have not found in the works cited.

\begin{table}[htbp]\centering\scriptsize
\caption{Antecedents and incremental contribution.}\label{tab:antecedents}
\begin{tabularx}{\textwidth}{@{}p{3.1cm}X X@{}}\toprule
Source & Previous result & What this paper adds or delimits\\\midrule
\citet{rothenberg1971}; \citet{catchpole1997}; \citet{cole2020} & Identification in parametric models; redundancy diagnostics. & Explicit maps and fibers, without claiming novelty for the composition principle.\\
\citet{jones2012}; \citet{gusmao2012} & Redundancy already present in the generalized inverse Weibull distribution. & Separates the baseline redundancy from the additional absorption by the generator; gives the two-dimensional fiber.\\
\citet{silva2019}; \citet{rodrigues2016}; \citet{lemonte2013} & Exponentiated Kumaraswamy-G class and particular inverse models. & Absorption criterion for exponential baselines and identification of the reduced coordinates.\\
\citet{cordeiro2013}; \citet{oguntunde2014} & Exponentiated generalized class; EGIE distribution. & Global injectivity of the EGIE for $a\ne1$, singular stratum $a=1$, singular reduced information on it, and $a$ as tail index.\\
\citet{tomazella2022}; \citet{gusmao2017,gusmao2021} & Reparametrizations free of non-identifiability in related models. & Unified treatment of inverse baselines; consequences for information, AIC/BIC and testing.\\
\citet{raue2009}; \citet{wieland2021} & Structural and practical identifiability; profile likelihood. & Contrasts the analytical score identity with numerical experiments; no automatic algorithm is proposed.\\\bottomrule
\end{tabularx}
\end{table}

\section{Collapse functions, fibers and statistical equivalence}\label{sec:collapse}
Let $\Theta\subseteq\R^k$ and define the parametric map $h:\Theta\to\cF$, $h(\theta)=F(\cdot;\theta)$, where $\cF$ is the set of probability laws under consideration.
\begin{defn}[Collapse function]
A map $\delta:\Theta\to\Psi$ is a collapse function for $h$ if there exists $h_*:\delta(\Theta)\to\cF$ such that $h=h_*\circ\delta$. We do not require $\delta$ to reduce dimension, although this is the relevant case for parameter redundancy.
\end{defn}
\begin{theorem}[Non-identifiability criterion]\label{th:criterion}
If $h=h_*\circ\delta$ and $\delta$ is not injective, then $h$ is not injective.
\end{theorem}
\begin{proof}
There are $\theta_1\ne\theta_2$ with $\delta(\theta_1)=\delta(\theta_2)$. By the factorization, $h(\theta_1)=h_*(\delta(\theta_1))=h_*(\delta(\theta_2))=h(\theta_2)$.
\end{proof}
\begin{defn}[Fiber and equivalence class]
For $\psi\in\delta(\Theta)$, the fiber is $\delta^{-1}(\psi)=\{\theta:\delta(\theta)=\psi\}$. The relation $\theta_1\sim_\delta\theta_2$ if and only if $\delta(\theta_1)=\delta(\theta_2)$ defines the classes $[\theta]_\delta=\delta^{-1}(\delta(\theta))$.
\end{defn}

\emph{Full statistical} equivalence must be distinguished from the equivalence induced by a particular reduction:
\begin{equation}\label{eq:equiv}
 \theta_1\sim_h\theta_2\ \Longleftrightarrow\ h(\theta_1)=h(\theta_2).
\end{equation}
\begin{prop}[Relation between the equivalences]\label{prop:equiv}
If $h=h_*\circ\delta$, then $[\theta]_\delta\subseteq[\theta]_h$ for every $\theta$. Equality holds for every $\theta$ if and only if $h_*$ is injective on $\delta(\Theta)$.
\end{prop}
\begin{proof}
If $\delta(\vartheta)=\delta(\theta)$, then $h(\vartheta)=h_*(\delta(\vartheta))=h_*(\delta(\theta))=h(\theta)$, which proves the inclusion. If $h_*$ is injective and $h(\vartheta)=h(\theta)$, then $h_*(\delta(\vartheta))=h_*(\delta(\theta))$ gives $\delta(\vartheta)=\delta(\theta)$; hence $[\theta]_h\subseteq[\theta]_\delta$. Conversely, suppose all classes coincide and $h_*(\psi_1)=h_*(\psi_2)$. Choose $\theta_i$ with $\delta(\theta_i)=\psi_i$. Then $\theta_2\in[\theta_1]_h=[\theta_1]_\delta$, so $\psi_1=\psi_2$.
\end{proof}

\begin{remark}
Passing to the quotient $\Theta/\!\sim_\delta$ removes the ambiguity described by $\delta$, but the full statistical quotient is $\Theta/\!\sim_h$. They coincide only under the hypothesis of Proposition~\ref{prop:equiv}. This matters on the stratum $a=1$ of Section~\ref{sec:identification}.
\end{remark}

\begin{lemma}[Local dimension of regular fibers]
If $\Theta$ is open in $\R^k$ and $\delta:\Theta\to\R^r$ is $C^1$ with constant rank $r<k$, every non-empty fiber is locally a submanifold of dimension $k-r$.
\end{lemma}
\begin{proof}
By the constant rank theorem, in suitable local coordinates $\delta$ is the projection onto $r$ coordinates; the remaining $k-r$ coordinates are free.
\end{proof}

\section{A general power-absorption rule}\label{sec:absorption}
Consider a baseline of the form
\begin{equation}\label{eq:base}
 G_0(x;\kappa,\zeta)=\exp\{-\kappa T(x;\zeta)\},\qquad\kappa>0,
\end{equation}
with $T(x;\zeta)\ge0$. For $G_0$ to be a distribution function, $T$ must also be non-increasing and right-continuous on the support, with $T\to\infty$ at the lower endpoint and $T\to0$ at the upper endpoint; the exponential form alone does not guarantee these properties. Raising \eqref{eq:base} to the power $\rho>0$ gives
\begin{equation}\label{eq:power}
 G_0(x;\kappa,\zeta)^\rho=\exp\{-(\rho\kappa)T(x;\zeta)\}.
\end{equation}
\begin{theorem}[Absorption for exponential baselines]\label{th:general}
If the baseline has the form \eqref{eq:base}, family \eqref{eq:ekw} depends on $(\rho,\kappa)$ only through $\lambda=\rho\kappa$. The map $\delta(a,b,\rho,\kappa,\zeta)=(a,b,\rho\kappa,\zeta)$ is a non-injective collapse function on any domain that contains, together with each point, the curve $\{(\rho/t,t\kappa):t>0\}$ in the $(\rho,\kappa)$ coordinates. On such a domain the original parametrization is not identifiable.
\end{theorem}
\begin{proof}
Substituting \eqref{eq:power} into \eqref{eq:ekw} yields $F(x)=[1-\{1-\exp(-\lambda T(x;\zeta))\}^a]^b$, which depends on $(\rho,\kappa)$ only through $\lambda$. For every $t>0$, $(\rho/t)(t\kappa)=\rho\kappa$, so $\delta$ is not injective, and Theorem~\ref{th:criterion} applies.
\end{proof}

The condition is \emph{sufficient}, not necessary: other statistical coincidences may exist without closure of the baseline under powers. Nor does the result presuppose that $T$ is known or that the reduced parametrization is already identifiable.

\section{Inverse baselines and the power function distribution}\label{sec:applications}
\subsection{Power function}
For $0<x<\beta$, let $G_0(x;\gamma,\beta)=(x/\beta)^\gamma$ with $\gamma,\beta>0$. It has the form \eqref{eq:base} with $\kappa=\gamma$ and $T(x)=\log(\beta/x)$. Since $G_0^\rho=(x/\beta)^{\gamma\rho}$, set $\lambda=\gamma\rho$ and
\begin{equation}
\delta_{\mathrm{PF}}(a,b,\rho,\gamma,\beta)=(a,b,\lambda,\beta),\qquad
[(a,b,\rho,\gamma,\beta)]_{\delta_{\mathrm{PF}}}=\{(a,b,\rho/t,t\gamma,\beta):t>0\}.
\end{equation}
The support $(0,\beta)$ identifies $\beta$. With $y=-\log(x/\beta)$, the reduced distribution has the form of Theorem~\ref{th:identification}; hence $(a,b,\lambda,\beta)$ is identifiable on $a\ne1$ and collapses further to $b\lambda$ when $a=1$.

\subsection{Generalized inverse Weibull: pre-existing redundancy}
The baseline used by \citet{gusmao2011} can be written as
\begin{equation}\label{eq:giw}
 G_0(x;\alpha,\beta,\gamma)=\exp\{-\gamma(\beta/x)^\alpha\}
 =\exp\{-\gamma\beta^\alpha x^{-\alpha}\},\qquad x>0.
\end{equation}
Before $\rho$ is introduced, the baseline depends on $(\beta,\gamma)$ only through $\gamma\beta^\alpha$, the point at the centre of the exchange between \citet{jones2012} and \citet{gusmao2012}. The generator introduces the combination
\begin{equation}
 \lambda=\rho\gamma\beta^\alpha,
 \qquad\delta_{\mathrm{GIW}}(a,b,\rho,\alpha,\beta,\gamma)=(a,b,\alpha,\lambda).
\end{equation}
The full fiber, two-dimensional in the interior of the positive domain, is
\begin{equation}\label{eq:giwfiber}
 \left[(a,b,\rho,\alpha,\beta,\gamma)\right]_{\delta_{\mathrm{GIW}}}
 =\left\{\left(a,b,\frac{\rho}{u t^\alpha},\alpha,t\beta,u\gamma\right):t,u>0\right\}.
\end{equation}
Indeed, $\{\rho/(u t^\alpha)\}(u\gamma)(t\beta)^\alpha=\rho\gamma\beta^\alpha$. The formula separates the \emph{two} redundant directions: one already present in the baseline and one introduced by the generator. The formal number of coordinates is six; the reduced number is four off the stratum $a=1$ and three on it.

\subsection{Particular inverse cases}
The other inverse power baselines follow by fixing $\gamma=1$ and, where appropriate, $\alpha$ (Table~\ref{tab:fibers}). These cases stem from a single mechanism; they are not five independent ones. Identification of the combination $\lambda$ must be distinguished from \emph{individual} identification of its constituents.
\begin{table}[htbp]\centering\small
\caption{Reduction maps and full fibers; other coordinates unchanged, $t,u>0$.}\label{tab:fibers}
\begin{tabularx}{.85\textwidth}{@{}p{4.2cm}p{2.5cm}X@{}}\toprule
Baseline & Combination $\lambda$ & Fiber\\\midrule
Power function & $\gamma\rho$ & $(\rho,\gamma)\mapsto(\rho/t,t\gamma)$\\
Generalized inverse Weibull & $\rho\gamma\beta^\alpha$ & $(\rho,\beta,\gamma)\mapsto(\rho/(ut^\alpha),t\beta,u\gamma)$\\
Inverse Weibull & $\rho\beta^\alpha$ & $(\rho,\beta)\mapsto(\rho/t^\alpha,t\beta)$\\
Inverse exponential & $\rho\beta$ & $(\rho,\beta)\mapsto(\rho/t,t\beta)$\\
Inverse Rayleigh & $\rho\beta^2$ & $(\rho,\beta)\mapsto(\rho/t^2,t\beta)$\\\bottomrule
\end{tabularx}
\end{table}

\section{Global identifiability after reduction}\label{sec:identification}
For $y>0$ define
\begin{equation}\label{eq:reduced}
 H(y;a,b,\lambda)=\left[1-\bigl\{1-e^{-\lambda y}\bigr\}^a\right]^b,
 \qquad a,b,\lambda>0.
\end{equation}
Depending on the application, $y=1/x$, $y=x^{-\alpha}$ or $y=-\log(x/\beta)$. With $y=1/x$, $F(x)=H(1/x)$ is the exponentiated generalized inverse exponential (EGIE) distribution of \citet{oguntunde2014}; we use this name for the reduced model.
\begin{theorem}[Identifiability of the reduced form]\label{th:identification}
On $\{(a,b,\lambda)\in(0,\infty)^3:a\ne1\}$, the map $(a,b,\lambda)\mapsto H(\cdot;a,b,\lambda)$ is injective. On the singular stratum $a=1$, $H(y;1,b,\lambda)=e^{-b\lambda y}$ depends only on $b\lambda$. Moreover, $a$ is determined by $H$ on the whole domain, so points with $a\ne1$ never produce the same law as points with $a=1$.
\end{theorem}
\begin{proof}
As $y\downarrow0$, $w(y)=\{1-e^{-\lambda y}\}^a=\lambda^a y^a\{1+O(y)\}\to0$ and $1-(1-w)^b=bw\{1+o(1)\}$. Hence
\[
1-H(y;a,b,\lambda)=b\lambda^a y^a\{1+o(1)\},
\]
and $H$ itself identifies $a$ through
\begin{equation}\label{eq:recovera}
 a=\lim_{y\downarrow0}\frac{\log\{1-H(y)\}}{\log y}.
\end{equation}
As $y\to\infty$, with $z=e^{-\lambda y}\downarrow0$ and $1-(1-z)^a=az\{1+o(1)\}$,
\begin{equation}\label{eq:lefttail}
 H(y;a,b,\lambda)=a^b e^{-b\lambda y}\{1+o(1)\}.
\end{equation}
Therefore $H$ determines
\[
 q=-\lim_{y\to\infty}\frac{\log H(y)}{y}=b\lambda,
 \qquad C=\lim_{y\to\infty}e^{qy}H(y)=a^b.
\]
If $a\ne1$, then $\log a\ne0$, so $b=\log C/\log a$ and $\lambda=q/b$; thus $a$, $b$ and $\lambda$ are individually determined. If $a=1$, $H(y)=e^{-b\lambda y}$, which shows that $b$ and $\lambda$ are not separately identified.
\end{proof}

\begin{remark}[$a$ as a tail index]\label{rem:tail}
For the EGIE, the first expansion in the proof gives $1-F(x)=b\lambda^a x^{-a}\{1+o(1)\}$ as $x\to\infty$: the survival function is regularly varying with index $-a$ (tail index $a$), and, for $r>0$, $\mathrm E(X^r)<\infty$ if and only if $r<a$. Expansion \eqref{eq:lefttail} gives $F(x)=a^b e^{-b\lambda/x}\{1+o(1)\}$ as $x\downarrow0$. Very large values of $a$ thus describe very light right tails, and samples without extreme observations carry little information to discriminate between large values of $a$. This explains the numerical behaviour reported in Section~\ref{sec:numerical}.
\end{remark}

\begin{cor}[Inverse exponential and power function]
The reduced forms for the inverse exponential ($y=1/x$) and power function ($y=-\log(x/\beta)$, with $\beta$ first identified by the support) baselines are identifiable for $a\ne1$. For $a=1$ there is the additional equivalence between $b$ and $\lambda$.
\end{cor}
\begin{prop}[Inverse Weibull with unknown exponent]
The family
\[
 F(x;\alpha,a,b,\lambda)=\left[1-\{1-e^{-\lambda x^{-\alpha}}\}^a\right]^b,
 \qquad x,\alpha,a,b,\lambda>0,
\]
is identifiable in $(\alpha,a,b,\lambda)$ when $a\ne1$. For $a=1$, $\alpha$ and $b\lambda$ are identifiable, but $b$ and $\lambda$ are not separately identifiable.
\end{prop}
\begin{proof}
As $x\downarrow0$, \eqref{eq:lefttail} with $y=x^{-\alpha}$ gives $-\log F(x)=b\lambda x^{-\alpha}-b\log a+o(1)$. Hence
\[
 \alpha=\lim_{x\downarrow0}\frac{\log\{-\log F(x)\}}{\log(1/x)}.
\]
Once $\alpha$ is identified, $y=x^{-\alpha}$ ranges over $(0,\infty)$, and Theorem~\ref{th:identification} recovers the remaining parameters, with the caveat $a=1$.
\end{proof}

\begin{remark}[Classes larger than the chosen fibers]
For the inverse exponential baseline, $\delta(a,b,\rho,\beta)=(a,b,\rho\beta)$ keeps $b$ fixed along fibers. If $a=1$, however, the vectors $(a,b,\rho,\beta)=(1,2,1,3)$ and $(1,3,1,2)$ give the same distribution although their images under $\delta$ differ. Thus the fiber of $\delta$ is a proper subset of the full statistical class, as in Proposition~\ref{prop:equiv}.
\end{remark}

\section{When direct absorption does not occur}\label{sec:noabs}
The power criterion does not extend to all baselines. Throughout this section we use that $1-u^\rho=\rho(1-u)\{1+o(1)\}$ as $u\uparrow1$.
\begin{prop}[Normal]\label{prop:normal}
If $\Phi((x-\mu)/\sigma)^\rho=\Phi((x-\mu_*)/\sigma_*)$ for all $x\in\R$, with $\sigma,\sigma_*,\rho>0$, then $\rho=1$, $\mu_*=\mu$ and $\sigma_*=\sigma$.
\end{prop}
\begin{proof}
With $z=(x-\mu)/\sigma$ the identity becomes $\Phi(z)^\rho=\Phi(Az+B)$, where $A=\sigma/\sigma_*>0$ and $B=(\mu-\mu_*)/\sigma_*$. By Mills' ratio, $1-\Phi(s)=\varphi(s)s^{-1}\{1+o(1)\}$ as $s\to\infty$. Taking logarithms of $1-\Phi(z)^\rho$ and $1-\Phi(Az+B)$ as $z\to\infty$,
\[
\log\rho-\tfrac{z^2}{2}-\log z=-\tfrac{(Az+B)^2}{2}-\log(Az+B)+o(1).
\]
Rearranging, $\tfrac{1}{2}(A^2-1)z^2+ABz+\tfrac{B^2}{2}+\log\rho+\log\{(Az+B)/z\}=o(1)$. The coefficient of $z^2$ must vanish, so $A=1$; then the coefficient of $z$ gives $B=0$; finally $\log\rho+\log A=0$ gives $\rho=1$. Hence $\sigma_*=\sigma$ and $\mu_*=\mu$.
\end{proof}
\begin{prop}[Gamma]\label{prop:gamma}
Let $G_{\alpha,\beta}$ be the gamma distribution function with shape $\alpha$ and rate $\beta$. If $G_{\alpha,\beta}(x)^\rho=G_{\alpha_*,\beta_*}(x)$ for all $x>0$, then $\rho=1$, $\alpha_*=\alpha$ and $\beta_*=\beta$.
\end{prop}
\begin{proof}
As $x\downarrow0$, $G_{\alpha,\beta}(x)=(\beta x)^\alpha\{1+o(1)\}/\Gamma(\alpha+1)$, so the left side behaves as a constant times $x^{\alpha\rho}$ and the right side as a constant times $x^{\alpha_*}$; hence $\alpha_*=\alpha\rho$. As $x\to\infty$, $1-G_{\alpha,\beta}(x)=(\beta x)^{\alpha-1}e^{-\beta x}\{1+o(1)\}/\Gamma(\alpha)$, so
\[
\log\rho-\beta x+(\alpha-1)\log x+c=-\beta_* x+(\alpha_*-1)\log x+c_*+o(1)
\]
for constants $c,c_*$. Comparing the linear terms gives $\beta_*=\beta$, and comparing the logarithmic terms gives $\alpha_*=\alpha$. Together with $\alpha_*=\alpha\rho$, this yields $\rho=1$.
\end{proof}
\begin{prop}[Weibull, exponential and Rayleigh]\label{prop:weibull}
Let $W_{\nu,\sigma}(x)=1-\exp\{-(x/\sigma)^\nu\}$, $x>0$. If $W_{\nu,\sigma}^\rho=W_{\nu_*,\sigma_*}$ on $(0,\infty)$, then $\rho=1$, $\nu_*=\nu$ and $\sigma_*=\sigma$. The exponential ($\nu=1$) and Rayleigh ($\nu=2$) families are special cases.
\end{prop}
\begin{proof}
As $x\downarrow0$, $W_{\nu,\sigma}(x)=(x/\sigma)^\nu\{1+o(1)\}$, so $\nu_*=\nu\rho$. As $x\to\infty$, taking logarithms of the survival functions,
\[
\log\rho-(x/\sigma)^\nu=-(x/\sigma_*)^{\nu_*}+o(1).
\]
If $\nu_*\ne\nu$, or if $\nu_*=\nu$ and $\sigma_*\ne\sigma$, the difference $(x/\sigma_*)^{\nu_*}-(x/\sigma)^\nu$ diverges, a contradiction. Hence $\nu_*=\nu$, $\sigma_*=\sigma$, and then $\log\rho=0$.
\end{proof}
\begin{prop}[Pareto I]\label{prop:pareto}
Let $P_{x_m,\alpha}(x)=1-(x_m/x)^\alpha$ for $x\ge x_m>0$ and $0$ otherwise. If $P_{x_m,\alpha}^\rho=P_{x_{m*},\alpha_*}$ on $\R$, then $\rho=1$, $x_{m*}=x_m$ and $\alpha_*=\alpha$.
\end{prop}
\begin{proof}
Both sides are positive exactly on $(x_m,\infty)$ and $(x_{m*},\infty)$, respectively, so $x_{m*}=x_m$. As $x\downarrow x_m$, $P_{x_m,\alpha}(x)=\alpha(x-x_m)x_m^{-1}\{1+o(1)\}$; the left side behaves as a constant times $(x-x_m)^\rho$ and the right side as a constant times $(x-x_m)$, so $\rho=1$. Then $(x_m/x)^\alpha=(x_m/x)^{\alpha_*}$ for all $x>x_m$, so $\alpha_*=\alpha$.
\end{proof}
For the lognormal family, the change of variable $t=\log x$ reduces the question to Proposition~\ref{prop:normal}. These propositions only show that \emph{exact absorption of the power by the same baseline family} is impossible. By themselves they do not establish identifiability of the composite distribution for all values of $a$ and $b$.

The criterion of Theorem~\ref{th:general} concerns the \emph{distribution function} $G_0$, not the survival function $S_0=1-G_0$. This distinction prevents classifying the usual exponential, Weibull and Rayleigh families as absorbable: for $G_0(x)=1-e^{-\kappa x}$, $G_0^\rho$ is not an exponential distribution function when $\rho\ne1$, although $S_0^\rho=e^{-\rho\kappa x}$ remains in the survival family. Table~\ref{tab:closure} summarizes the classification.
\begin{table}[htbp]\centering\small
\caption{Exact closure of the distribution function under the power $G_0^\rho$, $\rho>0$.}\label{tab:closure}
\begin{tabularx}{\textwidth}{@{}p{4.0cm}p{2.6cm}X@{}}\toprule
Baseline & Power absorbed & Justification\\\midrule
Power function & Yes & $G_0=(x/\beta)^\gamma$; the power replaces $\gamma$ by $\gamma\rho$.\\
Inverse exponential, inverse Rayleigh, inverse Weibull & Yes & $G_0=\exp(-\kappa x^{-\alpha})$; the power replaces $\kappa$ by $\rho\kappa$.\\
Exponential, Rayleigh, Weibull & No, unless $\rho=1$ & Proposition~\ref{prop:weibull}.\\
Normal, lognormal, gamma & No, unless $\rho=1$ & Propositions~\ref{prop:normal} and~\ref{prop:gamma}.\\
Pareto I & No, unless $\rho=1$ & Proposition~\ref{prop:pareto}.\\
\bottomrule\end{tabularx}
\end{table}

\section{Inferential consequences}\label{sec:inference}
If $f(x;\theta)=f_*(x;\delta(\theta))$, then for an independent sample
\begin{equation}
 \ell(\theta)=\sum_{i=1}^n\log f(X_i;\theta)=\ell_*(\delta(\theta)).
\end{equation}
Thus $\ell$ is constant on each fiber, and every point of the fiber of a maximizer also maximizes $\ell$. If $J(\theta)=D\delta(\theta)$, the chain rule gives $U_\theta=J^\top U_\psi$. Under the usual regularity conditions for the expected information,
\begin{equation}\label{eq:fisher}
 I_\theta=J^\top I_\psi J,
 \qquad\rank(I_\theta)\le\rank J<k.
\end{equation}
For the inverse exponential baseline, in logarithmic coordinates of $(a,b,\rho,\beta)$ and with reduction $(a,b,\lambda)$,
\[
 D\delta_{\log}=\begin{pmatrix}1&0&0&0\\0&1&0&0\\0&0&1&1\end{pmatrix},
 \qquad\ker(D\delta_{\log})=\operatorname{span}\{(0,0,1,-1)^\top\},
\]
so the rank does not exceed three and the information matrix of the four formal parameters is exactly singular.

\begin{prop}[Exact score identity along the fiber]\label{prop:score}
In the original parametrization of the inverse exponential case, $\theta=(a,b,\rho,\beta)$ and $\lambda=\rho\beta$, for every sample at which the density is positive,
\begin{equation}\label{eq:identscore}
\rho\,\frac{\partial\ell}{\partial\rho}-\beta\,\frac{\partial\ell}{\partial\beta}=0.
\end{equation}
In particular, if the expected information exists, $v_\theta=(0,0,\rho,-\beta)^\top$ lies in its kernel; in logarithmic coordinates the direction is $(0,0,1,-1)^\top$.
\end{prop}
\begin{proof}
By the factorization, $\ell(a,b,\rho,\beta)=\ell_*(a,b,\rho\beta)$, so $\partial_\rho\ell=\beta\,\partial_\lambda\ell_*$ and $\partial_\beta\ell=\rho\,\partial_\lambda\ell_*$; the inner product of the score with $v_\theta$ is zero. Since the identity holds pointwise, $I_\theta v_\theta=\mathrm E(U_\theta U_\theta^\top)v_\theta=0$.
\end{proof}

\begin{prop}[Second score identity on the stratum $a=1$]\label{prop:score2}
In the reduced model, for every sample and every $b,\lambda>0$,
\begin{equation}\label{eq:identscore2}
\left.\left(b\,\frac{\partial\ell_*}{\partial b}-\lambda\,\frac{\partial\ell_*}{\partial\lambda}\right)\right|_{a=1}=0.
\end{equation}
Consequently, if the expected information exists, $I_\psi$ is singular at every point $(1,b,\lambda)$, with $(0,b,-\lambda)^\top$ in its kernel; in the original inverse exponential parametrization, $I_\theta$ has nullity at least two at $a=1$, with kernel containing $(0,0,\rho,-\beta)^\top$ and $(0,b,-\rho,0)^\top$.
\end{prop}
\begin{proof}
At $a=1$, $\ell_*(1,b,\lambda)=g(b\lambda)$ with $g(\tau)=\sum_i\log\{\tau X_i^{-2}e^{-\tau/X_i}\}$. Differentiating in $b$ and $\lambda$ with $a=1$ held fixed gives $\partial_b\ell_*=\lambda g'(b\lambda)$ and $\partial_\lambda\ell_*=b g'(b\lambda)$, whence \eqref{eq:identscore2}; the kernel statement for $I_\psi$ follows as in Proposition~\ref{prop:score}. For $I_\theta=J^\top I_\psi J$, the vector $(0,0,\rho,-\beta)^\top$ lies in $\ker J$, and $J(0,b,-\rho,0)^\top=(0,b,-\rho\beta)^\top=(0,b,-\lambda)^\top\in\ker I_\psi$; the two vectors are linearly independent.
\end{proof}
Proposition~\ref{prop:score2} shows that the reduced model is itself non-regular on $\{a=1\}$, which is the source of the non-standard behaviour of tests and estimators near this stratum (Section~\ref{sec:h0}).

\begin{remark}[Observed Hessian versus expected information]
Identity \eqref{eq:identscore} holds everywhere, not only at stationary points. The observed Hessian of $\ell_*\circ\delta$ contains, besides $J^\top\nabla^2\ell_*J$, a term with the second derivatives of $\delta$ weighted by the reduced score; this term vanishes at a stationary point of the reduced model but not in general. Hence $v_\theta$ is a null direction of the observed Hessian only at the stationary point, whereas the kernel of the expected information is present at every regular point. The condition number of a numerical Hessian depends on units and does not replace this argument.
\end{remark}

\subsection{AIC and BIC}
If the fit lies in the regular region $a\ne1$ and the reduced model satisfies the usual conditions, the family actually fitted has $k=3$ parameters. Counting four formal coordinates adds $2$ to the AIC and $\log n$ to the BIC \emph{without changing the maximized log-likelihood}. In their usual form, these criteria should not be applied mechanically near the stratum $a=1$, where the local geometry is different \citep{akaike1974,schwarz1978}.

\subsection{Testing \texorpdfstring{$H_0:a=1$}{H0: a=1}}\label{sec:h0}
The set $\{a=1\}$ is an \emph{interior singular stratum}, not a boundary of the domain $a>0$. On it only $\tau=b\lambda$ is identified, and the submodel has distribution function $F_0(x;\tau)=e^{-\tau/x}$, $x>0$. The test of $H_0:a=1$ does not satisfy Wilks' conditions and should not automatically use a $\chi^2$ reference with the formal difference in the number of parameters: a nuisance parameter is present only under the alternative \citep{davies1977}. An operational approach is to calibrate the likelihood ratio by a \emph{parametric bootstrap under the null}, refitting both models on each sample. One-dimensional profiles of $a$ help to examine the geometry of the contrast, but they do not provide the critical value.

\section{Empirical reanalysis and Monte Carlo experiments}\label{sec:numerical}
\subsection{Likelihood and numerical protocol}
The main application uses variable \texttt{Wind} of \texttt{datasets::airquality} in R \citep{rcore2024}: $n=153$ daily values of the average wind speed (mph) at 07:00 and 10:00 at LaGuardia Airport, New York, from May to September 1973. A second application uses the $n=272$ waiting times (minutes) to the next eruption of the Old Faithful geyser in \texttt{datasets::faithful}, whose shape differs. Neither data set consists of failure times, and there is no censoring. For $x>0$,
\begin{align}\label{eq:lik}
 F(x;a,b,\lambda)&=[1-\{1-e^{-\lambda/x}\}^{a}]^b,\\
 f(x;a,b,\lambda)&=\frac{ab\lambda}{x^2}e^{-\lambda/x}(1-e^{-\lambda/x})^{a-1}[1-(1-e^{-\lambda/x})^a]^{b-1}.
\end{align}
A naive evaluation of \eqref{eq:lik} fails in double precision when $v=\lambda/x$ is large, because $1-e^{-v}$ rounds to one: at the wind estimate, the naive formula returns $F(1.7)=0$, whereas the correct value is $4.07\times10^{-5}$. Let $\operatorname{log1mexp}(s)=\log(1-e^{s})$ for $s<0$, evaluated as $\log\{-\operatorname{expm1}(s)\}$ when $s>-\log2$ and as $\operatorname{log1p}(-e^{s})$ otherwise, which is accurate in both tails \citep{maechler2012}. We evaluate
\[
\log F(x)=b\operatorname{log1mexp}\bigl\{a\operatorname{log1mexp}(-v)\bigr\}\quad(v\le35),\qquad
\log F(x)=b(\log a-v)\quad(v>35),
\]
and the log-density in $z=(\log a,\log b,\log\lambda)$ with the same functions, switching to the first-order expansion $\log f=b\log a+\log b+\log\lambda-2\log x-bv$ for $v>35$, where the absolute error in the log-density is of order $(1+b)\,a\,e^{-35}$; this is below $10^{-12}$ at the wind estimate and below $10^{-5}$ anywhere in the search box defined below. The quantile function is
\begin{equation}\label{eq:quantile}
 Q(u;a,b,\lambda)=-\lambda/L(u),\qquad L(u)=\log\{1-[1-u^{1/b}]^{1/a}\},\quad 0<u<1.
\end{equation}
With $\ell_p=(\log u)/b=\log p$ and $s=\operatorname{log1p}(-e^{\ell_p})/a$, we compute $L=\operatorname{log1mexp}(s)$ when $\ell_p\ge-30$ and $L=\ell_p-\log a+\operatorname{log1p}\{(1-a^{-1})e^{\ell_p}/2\}$ otherwise, using $1-(1-p)^{1/a}=(p/a)\{1+(1-a^{-1})p/2+O(p^2)\}$. Both safeguards matter at extreme parameter values. For $(a,b,\lambda)=(2,0.025,8)$ and $u=10^{-14}$, $u^{1/b}$ underflows and the direct formula returns $Q=0$, while the correct value is $Q=0.006201$; for $(a,b,\lambda)=(0.025,1.5,8)$ and $u=0.5$, $1-(1-p)^{1/a}$ rounds to one and the direct formula returns $Q=-\infty$, while the correct value is $Q=1.4899\times10^{18}$. With these formulas, $F\{Q(u)\}=u$ holds with relative error below $10^{-13}$ for $u\in[10^{-14},1-10^{-14}]$ at every data-generating parameter value used in this paper; near the corners of the search box $Q(u)$ can exceed the largest floating-point number, which is unavoidable. The analytical gradient was checked against central differences (maximum discrepancy $3\times10^{-8}$).

Fits used the L-BFGS-B algorithm \citep{byrd1995} in logarithmic coordinates, with eight pre-specified starting points and bounds $0.025\le a,b\le10^5$ and $0.03\le\lambda\le10^5$. A fit is called \emph{validated} when no coordinate lies within $10^{-3}$ of a bound (on the log scale), the maximum absolute score is below $0.05$ and the Hessian of the objective function is positive definite. The optimizer's exit code is not part of the criterion, because it depends on the implementation and on the tolerance rather than on the point reached. For the wind data, the L-BFGS-B routine of SciPy with relative tolerance $2.2\times10^{-13}$ stops with a line-search failure at the maximum. The \texttt{optim} function of R~4.2.2 reports convergence (code~0) at the same point with \texttt{factr}~$=10^3$ and returns the line-search failure (code~52) only for \texttt{factr} of order 1 to 10, again at the same point and with the same log-likelihood. With its default \texttt{factr}~$=10^7$, R stops slightly earlier, at $\widehat a=165.0943$; the fourth decimal of $\widehat a$ carries no information, since the standard error of $\log\widehat a$ is about 1 (Section~\ref{sec:stratum}). These criteria do not guarantee a global maximum.

\subsection{Real data and descriptive goodness of fit}
\begin{table}[htbp]\centering\small
\caption{EGIE fit to the wind data. Profile likelihood interval for $a$ ($\chi^2_1$, 95\%).}\label{tab:fit}
\begin{tabular}{@{}lr@{}}\toprule
$\widehat a$ & 165.0945 \\
$\widehat b$ & 0.2643 \\
$\widehat\lambda$ & 73.7204 \\
$\widehat\tau=\widehat b\widehat\lambda$ & 19.4812\\
$\widehat\ell$ & $-411.6559$ \\
AIC ($k=3$) & 829.3118 \\
BIC ($k=3$) & 838.4031 \\
Profile interval for $a$ & $[33.2,\ 2094.2]$\\
\bottomrule\end{tabular}
\end{table}
The representations $(\rho,\beta)=(73.7204,1)$, $(36.8602,2)$ and $(9.2151,8)$ of the four-coordinate parametrization give the same product $\rho\beta=\widehat\lambda$, up to rounding, and hence the same log-likelihood. Counting $k=4$ at the same maximum would give AIC $831.3118$ and BIC $843.4336$, a spurious penalty for the redundant coordinate.

\begin{figure}[htbp]\centering
\includegraphics[width=.72\textwidth]{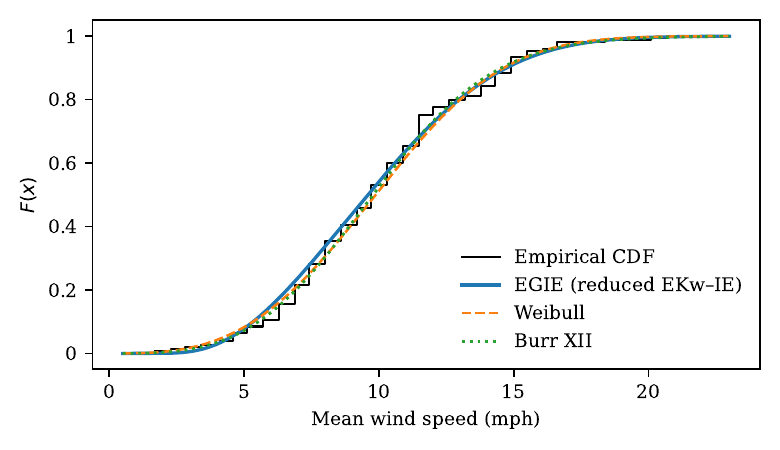}
\caption{Empirical distribution function of the wind data and models fitted by maximum likelihood.}\label{fig:cdfwind}
\end{figure}

In Table~\ref{tab:competitors}, the Weibull, gamma, lognormal, log-logistic and Burr XII models were fitted by maximum likelihood with location fixed at zero. The Kolmogorov--Smirnov (KS), Cramér--von Mises (CvM) and Anderson--Darling (AD) statistics were computed with the fitted distribution function and are used descriptively only: no $p$-values are attached, because the parameters were estimated and the observations contain ties.
\begin{table}[htbp]\centering\small
\caption{Exploratory comparison on two real data sets; smaller AIC/BIC indicates a better trade-off between fit and complexity \emph{within each data set}. For \texttt{faithful}, the EGIE estimate lies on the search bound $a=10^5$.}\label{tab:competitors}
\begin{tabular}{@{}llrrrrrr@{}}\toprule
Data & Model & $k$ & AIC & BIC & KS & CvM & AD\\\midrule
\texttt{Wind} & EGIE & 3 & 829.31 & 838.40 & 0.072 & 0.124 & 0.823 \\
 & Weibull & 2 & 820.96 & 827.02 & 0.083 & 0.107 & 0.643 \\
 & Gamma & 2 & 825.03 & 831.09 & 0.064 & 0.102 & 0.695 \\
 & Lognormal & 2 & 839.74 & 845.80 & 0.087 & 0.228 & 1.536 \\
 & Log-logistic & 2 & 830.58 & 836.64 & 0.062 & 0.095 & 0.850 \\
 & Burr XII & 3 & 821.56 & 830.65 & 0.067 & 0.075 & 0.475 \\
\texttt{faithful} & EGIE & 3 & 2157.52 & 2168.34 & 0.126 & 1.055 & 5.596 \\
 & Weibull & 2 & 2174.02 & 2181.23 & 0.127 & 1.233 & 7.065 \\
 & Gamma & 2 & 2209.85 & 2217.06 & 0.174 & 1.905 & 10.271 \\
 & Lognormal & 2 & 2220.60 & 2227.81 & 0.182 & 2.073 & 11.164 \\
 & Log-logistic & 2 & 2239.46 & 2246.68 & 0.148 & 1.666 & 10.504 \\
 & Burr XII & 3 & 2176.31 & 2187.12 & 0.124 & 1.221 & 7.138 \\
\bottomrule
\end{tabular}
\end{table}
For the wind data, the Weibull model has a smaller AIC than the EGIE (820.96 versus 829.31), and the Burr XII has the smallest CvM and AD distances; the EGIE is therefore not the preferred model for these data (Figure~\ref{fig:cdfwind}). For \texttt{faithful}, the EGIE has the smallest AIC, but the estimate reaches the search bound $a=10^5$. Table~\ref{tab:sensfaithful} shows that the log-likelihood keeps increasing when the upper bound on $a$ is enlarged: no interior maximum was found, and the reported value is an optimum constrained to the numerical box, insufficient to support any claim of superiority. By Remark~\ref{rem:tail}, this suggests that the data call for a lighter right tail than the family can accommodate with finite $a$. The well-known bimodality of the waiting times further limits the interpretation of the unimodal families compared.
\begin{table}[htbp]\centering\small
\caption{Sensitivity of the EGIE fit to \texttt{faithful} to the upper bound on $a$ (eight starting points per search). The bound was active in every row; the score norm, in logarithmic coordinates, does not correspond to a validated interior fit.}\label{tab:sensfaithful}
\begin{tabular}{@{}rrrr@{}}\toprule
Upper bound on $a$ & $\widehat\ell$ & AIC ($k=3$) & $\|U_{\log}\|_\infty$\\\midrule
$10^5$ & $-1075.7611$ & 2157.5222 & 1.7066 \\
$10^6$ & $-1072.6464$ & 2151.2929 & 1.0409 \\
$10^7$ & $-1070.8114$ & 2147.6228 & 0.5804 \\
\bottomrule\end{tabular}
\end{table}

\subsection{Distance to the singular stratum \texorpdfstring{$a=1$}{a=1}}\label{sec:stratum}
On the stratum $a=1$, restricted maximum likelihood has a closed form:
\begin{equation}\label{eq:restricted}
\widehat\tau_0=\frac{n}{\sum_{i=1}^n X_i^{-1}}=8.442098,\qquad
\widehat\ell_0=n\log\widehat\tau_0-2\sum_{i=1}^n\log X_i-\widehat\tau_0\sum_{i=1}^n X_i^{-1}=-508.123677.
\end{equation}
The observed statistic is $D=2(\widehat\ell-\widehat\ell_0)=192.9356$. To calibrate it, we generated $1000$ samples from $F_0(\cdot;\widehat\tau_0)$ (seed 20261106) and refitted both models on each. No simulated statistic reached the observed value: the maximum was $18.48$ and the 95\% quantile $5.29$, so the Monte Carlo $p$-value is $\widehat p=\{1+\#(D^*_j\ge D)\}/(B+1)=1/1001\approx0.001$, the smallest value attainable with $B=1000$. The unrestricted fit was validated in 493 samples, reached a search bound in 504, and failed the score or Hessian criterion at an interior point of the flat ridge in the remaining 3. Bound hits are expected under the null, where $(b,\lambda)$ is not identifiable (Proposition~\ref{prop:score2}); in those cases the simulated statistic is a lower bound for the supremum of the likelihood ratio. Given the distance between $18.48$ and $192.94$, this limitation does not affect the conclusion.

\begin{figure}[htbp]\centering
\includegraphics[width=.72\textwidth]{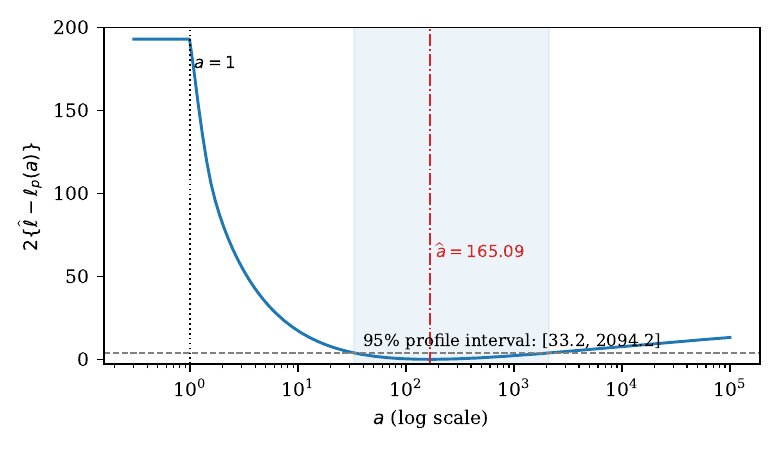}
\caption{Profile likelihood deviance of $a$ for the wind data. The dashed horizontal line marks $3.84$; the shaded band is the 95\% profile interval.}\label{fig:profile}
\end{figure}

Figure~\ref{fig:profile} shows the profile log-likelihood of $a$, with $(b,\lambda)$ re-estimated at each point. Because $\widehat a$ lies inside the regular region, the $\chi^2_1$ calibration of the profile is asymptotically valid and yields the interval $[33.2,\,2094.2]$ for $a$, with critical value $\chi^2_{1;0.95}=3.8415$. The interval excludes $a=1$ by a wide margin but spans almost two orders of magnitude; its asymmetry reflects the scarce information on large values of the tail index (Remark~\ref{rem:tail}). On the log scale, the Wald standard error of $\log\widehat a$ is $1.01$, against $0.31$ and $0.25$ for $\log\widehat b$ and $\log\widehat\lambda$.

\subsection{Parametric bootstrap}
\begin{figure}[htbp]\centering
\includegraphics[width=.72\textwidth]{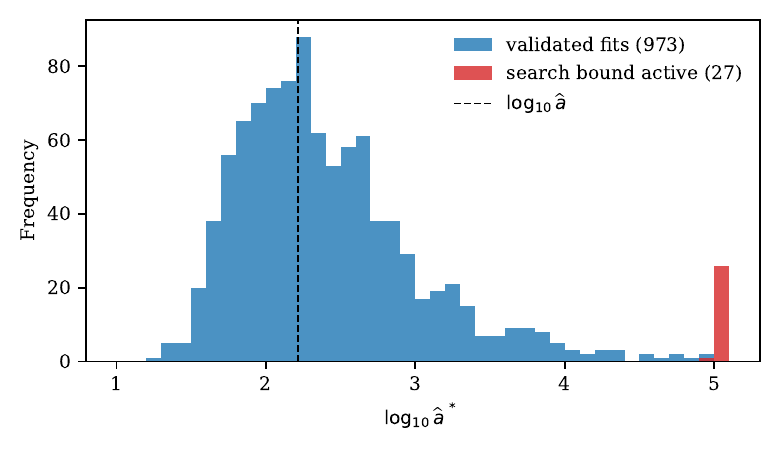}
\caption{Distribution of $\log_{10}\widehat a^{\,*}$ over the 1000 parametric bootstrap replicates, separating validated fits from fits with an active bound.}\label{fig:boot}
\end{figure}

We generated $B=1000$ samples from the fitted EGIE (seed 20261105) using \eqref{eq:quantile}. Each replicate was fitted from the eight pre-specified starting points and from the original estimate. Of the 1000 replicates, 973 were validated and 27 ended on a search bound (always the upper bound on $a$). Table~\ref{tab:boot} reports quantiles conditional on the validated replicates; they describe the variability of the estimator and are not automatically intervals with 95\% nominal coverage.
\begin{table}[htbp]\centering\small
\caption{Parametric bootstrap for the wind data: quantiles of the 973 validated replicates.}\label{tab:boot}
\begin{tabular}{@{}lrrrr@{}}\toprule
Parameter & Estimate & 2.5\% & Median & 97.5\%\\\midrule
$a$ & 165.0945 & 38.475 & 191.552 & 7519.322 \\
$b$ & 0.2643 & 0.117 & 0.256 & 0.502 \\
$\lambda$ & 73.7204 & 45.604 & 75.966 & 142.892 \\
$\tau=b\lambda$ & 19.4812 & 16.062 & 19.577 & 24.840\\
\bottomrule
\end{tabular}
\end{table}
No replicate produced $\widehat a^{\,*}<1$, but 136 validated replicates had $\widehat a^{\,*}>10^3$ and 19 had $\widehat a^{\,*}>10^4$ (Figure~\ref{fig:boot}). The conclusion agrees with the profile: the fit is far from the singular stratum, precision on $a$ is low for large values, and $\tau=b\lambda$ is estimated much more precisely than $b$ and $\lambda$ separately.

\subsection{Factorial Monte Carlo study}
\begin{figure}[htbp]\centering
\includegraphics[width=.95\textwidth]{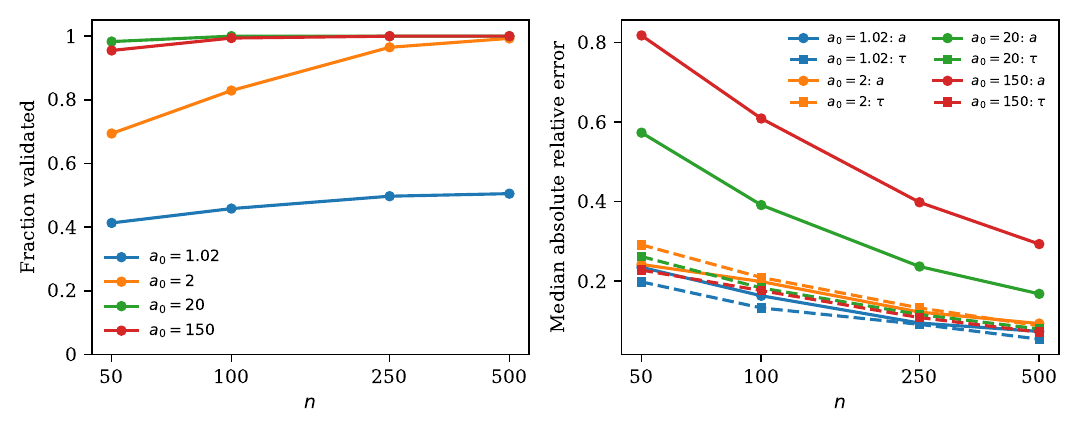}
\caption{Factorial Monte Carlo study: fraction of validated fits (left) and MARE of $a$ and of $\tau=b\lambda$ (right), by $a_0$ and $n$.}\label{fig:grid}
\end{figure}

The design fixes $b_0=1.5$ and $\lambda_0=8$ (so $\tau_0=12$), varies $a_0\in\{1.02,2,20,150\}$ and $n\in\{50,100,250,500\}$, and generates $R=1000$ replicates per cell (seed 20261104), for a total of $16\,000$ samples. The value $a_0=1.02$ approaches the singular stratum, and $a_0=150$ explores the region of large tail index. Table~\ref{tab:grid} reports the numbers of validated fits and of fits with an active bound, the median absolute relative error (MARE) for each coordinate and for $\tau$, computed over all replicates, and the coverage of 95\% Wald intervals on the log scale for $b$ and $\tau$, computed \emph{conditionally} on the validated replicates.
\begin{table}[htbp]\centering\scriptsize
\caption{Factorial Monte Carlo design with $R=1000$ replicates per cell. MARE: median absolute relative error; Cov.: conditional coverage of 95\% Wald intervals.}\label{tab:grid}
\begin{tabular}{@{}rrrrrrrrrr@{}}\toprule
$n$ & $a_0$ & Validated & Bound & MARE $a$ & MARE $b$ & MARE $\lambda$ & MARE $\tau$ & Cov.\ $b$ & Cov.\ $\tau$\\\midrule
50 & 1.02 & 413 & 586 & 0.235 & 0.983 & 2.861 & 0.198 & 0.923 & 0.973 \\
50 & 2.00 & 694 & 305 & 0.242 & 0.959 & 0.996 & 0.291 & 0.898 & 0.929 \\
50 & 20.00 & 983 & 17 & 0.573 & 0.578 & 0.389 & 0.262 & 0.956 & 0.957 \\
50 & 150.00 & 955 & 45 & 0.818 & 0.492 & 0.314 & 0.228 & 0.978 & 0.968 \\
100 & 1.02 & 458 & 540 & 0.163 & 0.983 & 1.973 & 0.133 & 0.910 & 0.967 \\
100 & 2.00 & 829 & 171 & 0.199 & 0.781 & 0.888 & 0.209 & 0.905 & 0.920 \\
100 & 20.00 & 1000 & 0 & 0.391 & 0.401 & 0.252 & 0.183 & 0.963 & 0.961 \\
100 & 150.00 & 994 & 6 & 0.609 & 0.348 & 0.207 & 0.176 & 0.958 & 0.964 \\
250 & 1.02 & 497 & 498 & 0.095 & 0.983 & 1.015 & 0.092 & 0.873 & 0.958 \\
250 & 2.00 & 965 & 34 & 0.123 & 0.577 & 0.544 & 0.133 & 0.925 & 0.945 \\
250 & 20.00 & 1000 & 0 & 0.237 & 0.245 & 0.145 & 0.116 & 0.967 & 0.961 \\
250 & 150.00 & 1000 & 0 & 0.398 & 0.214 & 0.119 & 0.109 & 0.956 & 0.957 \\
500 & 1.02 & 505 & 487 & 0.074 & 0.983 & 2.202 & 0.054 & 0.895 & 0.980 \\
500 & 2.00 & 993 & 7 & 0.093 & 0.423 & 0.389 & 0.088 & 0.948 & 0.950 \\
500 & 20.00 & 1000 & 0 & 0.168 & 0.171 & 0.102 & 0.080 & 0.960 & 0.959 \\
500 & 150.00 & 1000 & 0 & 0.293 & 0.147 & 0.086 & 0.072 & 0.958 & 0.947 \\
\bottomrule\end{tabular}
\end{table}
Near $a=1$, about half of the replicates end on a search bound even with $n=500$, and the MAREs of $b$ and $\lambda$ do not decrease with $n$ (those of $\lambda$ even exceed 1): they measure the distance between the true values and the bounds of the optimization box, not the precision of the estimator. For instance, $|0.025-1.5|/1.5=0.983$ is exactly the MARE of $b$ in all four rows with $a_0=1.02$. In this region only $\tau=b\lambda$, the combination identifiable on the stratum, is estimated with an error that decreases with $n$, and the same holds for $a$. Away from the stratum, validation rates approach 1 and all errors decrease with $n$, although $a$ remains the least precise coordinate when $a_0=150$, in agreement with Remark~\ref{rem:tail} (Figure~\ref{fig:grid}). Near the stratum the conditional Wald coverage of $b$ falls below the nominal level (0.873 to 0.923), whereas that of $\tau$ stays close to or above it. Wald coverages are conditional on a successful fit and cannot be extended to non-validated replicates.

\subsection{Invariance along a fiber}
By Proposition~\ref{prop:score}, for any $\rho,\beta>0$ with $\rho\beta=\widehat\lambda$ the densities and the likelihood coincide. In our implementation the log-likelihood difference between points on the fiber is zero to machine precision, whereas off the fiber (with $\beta=1$ and $\rho$ ranging from $\widehat\lambda/4$ to $4\widehat\lambda$) the log-likelihood drops by up to about $4013$ units (at $\rho=\widehat\lambda/4$). This check verifies the implementation; it is not independent evidence of identifiability.

\section{Discussion and limitations}
The factorization $h=h_*\circ\delta$ is an elementary algebraic principle, not a new discovery. The defensible contribution lies in the complete description of the fibers (in particular the two-dimensional redundancy of the generalized inverse Weibull baseline), in the distinction between the relations $\sim_\delta$ and $\sim_h$, in the proof of global identifiability of the reduced form off the stratum $a=1$, in the singularity of the reduced information on that stratum, in the interpretation of $a$ as a tail index, and in the analysis of the inferential consequences.

The closure criterion for $G_0^\rho$ is sufficient for absorption but is not a necessary and sufficient test of identifiability of the generated family. For the usual exponential, Weibull and Rayleigh families, the \emph{survival function} is closed under powers while the \emph{distribution function} is not, a distinction often overlooked in informal generalizations.

Empirically, the stratum $a=1$ is clearly rejected for the wind data, but the EGIE does not outperform the Weibull and Burr XII models on these data, and no interior maximum was found for \texttt{faithful}. The factorial study depends on the bounds and on the validation criterion adopted; Wald coverages are conditional on a successful fit. The data sets serve to illustrate the geometry of the likelihood, not to establish empirical superiority of the model. Two natural extensions are left open: the limiting distribution of $D$ under $a=1$, in the spirit of \citet{davies1977}, and a necessary and sufficient absorption criterion for an arbitrary baseline $G_0$.

Profile likelihood, rank-based methods and data cloning are complementary tools for investigating structural and practical identification \citep{raue2009,wieland2021,cole2020}. In a Bayesian analysis, a proper prior on $(\rho,\beta)$ may induce a proper posterior, but it \emph{adds no sample information along a fiber of constant likelihood}: the split of $\lambda$ is governed by the prior. It is preferable to place the prior directly on the identifiable combination when it is the inferential target.

\section{Conclusions}
The collapse-function systematization makes explicit the algebraic equivalences induced by the parametrization and, together with the analysis of the reduced map, separates them from full statistical equivalence. We established the dimension of the fibers for the inverse baselines considered, the global identifiability of the reduced form for $a\ne1$, and the loss of dimension and singular information on the stratum $a=1$. The exact score identities and the kernel of the expected information establish the inferential consequences without relying on the numerical conditioning of the Hessian. The applications and simulations show that removing structural redundancy does not guarantee uniform precision: near $a=1$, $a$ and $b\lambda$ are estimated with errors that decrease with the sample size while $b$ and $\lambda$ separately are not, and for large $a$ information on the tail index is scarce.

\section*{Data and code availability}
The \texttt{airquality} and \texttt{faithful} data sets are available in the R package \texttt{datasets} \citep{rcore2024}. Numerical results were obtained with Python~3, NumPy and SciPy. The Python programs that produced every table and figure, the seeds and the per-replicate results of the bootstrap and Monte Carlo experiments are distributed as ancillary files with the arXiv version of this paper (directory \texttt{anc/}). An equivalent R implementation of the fit, the profile interval, the test of $H_0:a=1$, the bootstraps and the Monte Carlo study is listed in Appendix~\ref{app:R}; it was run in R~4.2.2, where the deterministic results for the wind data agree with Table~\ref{tab:fit} to the printed precision.

\appendix
\section{R implementation}\label{app:R}
The program below implements the stable distribution and quantile functions of Section~\ref{sec:numerical}, the log-likelihood with its analytical gradient, the validation criterion, the fit to the wind data, the profile likelihood interval for $a$, the bootstrap test of $H_0:a=1$, the parametric bootstrap and the factorial Monte Carlo study. It follows the same protocol as the Python implementation used for the tables. The program was run in R~4.2.2; the gradient check, the fit to the wind data, the distribution and quantile functions and the statistic $D$ agree with the values reported in Section~\ref{sec:numerical}. Because R uses a different random number generator, simulated quantities will differ from Tables~\ref{tab:boot} and~\ref{tab:grid} within Monte Carlo error. The competing models, the \texttt{faithful} sensitivity analysis and the figures are produced by the Python programs in the ancillary files.
\begin{lstlisting}[style=rcode]
# R implementation of the EGIE (reduced EKw-IE) analysis.
# The numerical results reported in the paper were obtained with the Python
# implementation in the supplementary material; R uses a different random number
# generator, so simulated quantities will differ from the tables, while the
# point estimates for the wind data do not depend on random numbers.
# Data: datasets::airquality$Wind.

lo <- log(c(0.025, 0.025, 0.03)); up <- log(rep(1e5, 3))

# Negative log-likelihood and gradient in z = (log a, log b, log lambda).
# For v = lambda/x > 35 the first-order tail expansion avoids log(0).
eval_safe <- function(z, y) {
  a <- exp(z[1]); b <- exp(z[2]); lam <- exp(z[3])
  v <- lam / y
  if (any(!is.finite(v)) || any(v <= 0)) return(list(obj = 1e80, grad = rep(0, 3)))
  N <- v <= 35
  ll <- numeric(length(y)); da <- ll; db <- ll; dl <- ll
  if (any(N)) {
    vv <- v[N]; yy <- y[N]
    t <- ifelse(vv < log(2), log(-expm1(-vv)), log1p(-exp(-vv)))  # log(1 - e^-v)
    at <- a * t; w <- log(-expm1(at))                               # log(1 - (1 - e^-v)^a)
    rat <- exp(at) / (-expm1(at)); dt <- vv / expm1(vv)
    ll[N] <- sum(z) - 2 * log(yy) - vv + (a - 1) * t + (b - 1) * w
    da[N] <- 1 + a * t - (b - 1) * a * t * rat
    db[N] <- 1 + b * w
    dl[N] <- 1 - vv + ((a - 1) - (b - 1) * a * rat) * dt
  }
  if (any(!N)) {
    vv <- v[!N]; yy <- y[!N]
    ll[!N] <- z[2] + b * z[1] + z[3] - 2 * log(yy) - b * vv
    da[!N] <- b
    db[!N] <- 1 + b * (z[1] - vv)
    dl[!N] <- 1 - b * vv
  }
  sc <- c(sum(da), sum(db), sum(dl))
  if (any(!is.finite(c(ll, sc)))) return(list(obj = 1e80, grad = rep(0, 3)))
  list(obj = -sum(ll), grad = -sc)
}
nll  <- function(z, y) eval_safe(z, y)$obj
grad <- function(z, y) eval_safe(z, y)$grad

# log(1 - e^s) for s < 0, accurate in both tails (Maechler, 2012).
log1mexp <- function(s) suppressWarnings(ifelse(s > -log(2), log(-expm1(s)), log1p(-exp(s))))

# Stable distribution function: log F = b log1mexp{a log1mexp(-v)}, v = lambda/x,
# with log F = b (log a - v) for v > 35, where e^(-v) is negligible.
pegie <- function(x, z) {
  a <- exp(z[1]); b <- exp(z[2]); lam <- exp(z[3]); v <- lam / x
  exp(ifelse(v > 35, b * (log(a) - v), b * log1mexp(a * log1mexp(-v))))
}

# Stable quantile function Q(u) = -lambda / L, L = log{1 - (1 - u^(1/b))^(1/a)}.
# When p = u^(1/b) underflows, 1 - (1 - p)^(1/a) = (p/a){1 + (1 - 1/a)p/2 + O(p^2)}.
quantile_egie <- function(u, z) {
  a <- exp(z[1]); b <- exp(z[2]); lam <- exp(z[3])
  u <- pmax(1e-14, pmin(1 - 1e-14, u))
  lp <- log(u) / b
  s <- log1p(-exp(lp)) / a                 # log{(1 - p)^(1/a)}
  L <- ifelse(lp < -30, lp - log(a) + log1p((1 - 1/a) * exp(lp) / 2), log1mexp(s))
  -lam / L
}

# Eight pre-specified starting points, clipped to the box.
starts <- function(y) {
  m <- median(y)
  X <- rbind(c(.7, 1, m), c(1.25, 2, m/2), c(3, .8, m), c(12, 1.5, m),
             c(60, .5, m), c(250, .25, m), c(2, 3, m/3), c(30, .5, 2*m))
  log(pmax(matrix(exp(lo) * 1.0001, nrow(X), 3, byrow = TRUE),
           pmin(matrix(exp(up) * .9999, nrow(X), 3, byrow = TRUE), X)))
}
fit <- function(y, zextra = NULL) {
  S <- starts(y)
  if (!is.null(zextra)) S <- rbind(pmin(pmax(zextra, lo + 1e-4), up - 1e-4), S)
  o <- lapply(seq_len(nrow(S)), function(i)
    optim(S[i, ], nll, gr = grad, y = y, method = "L-BFGS-B", lower = lo, upper = up,
          control = list(maxit = 650, factr = 1e3, pgtol = 0)))
  val <- vapply(o, function(t) t$value, numeric(1))
  ok <- which(is.finite(val) & val < 1e30)
  if (!length(ok)) return(NULL)
  o[[ok[which.min(val[ok])]]]
}
# Validation: no active bound, small score, positive definite Hessian.
# The optimizer's exit code is recorded but not used.
validate <- function(f, y) {
  if (is.null(f)) return(c(valid = 0, bound = 0, exitcode0 = 0))
  hit <- any(f$par - lo < .001 | up - f$par < .001)
  fin <- is.finite(f$value) && f$value < 1e30
  g <- if (fin) max(abs(grad(f$par, y))) else Inf
  posdef <- FALSE
  if (!hit && g < .05) {
    H <- optimHess(f$par, nll, gr = grad, y = y)
    eig <- eigen((H + t(H)) / 2, symmetric = TRUE, only.values = TRUE)$values
    posdef <- all(is.finite(eig)) && min(eig) > 1e-6
  }
  c(valid = as.integer(fin && !hit && g < .05 && posdef),
    bound = as.integer(hit), exitcode0 = as.integer(f$convergence == 0))
}

# Gradient check by central differences.
z0 <- log(c(2.5, 1.4, 9)); yy <- c(.1, 1.7, 2.9, 5.4, 8, 10, 15, 20.7)
fd <- vapply(1:3, function(j) { e <- rep(0, 3); e[j] <- 1e-6
  (nll(z0 + e, yy) - nll(z0 - e, yy)) / 2e-6 }, numeric(1))
stopifnot(max(abs(fd - grad(z0, yy))) < 1e-5)

# Wind data: maximum likelihood fit.
x <- datasets::airquality$Wind
fw <- fit(x); zhat <- fw$par
cat("MLE (a, b, lambda):", exp(zhat), " logLik:", -fw$value, "\n")
cat("AIC:", 2 * fw$value + 6, " BIC:", 2 * fw$value + 3 * log(length(x)), "\n")
cat("exit code:", fw$convergence, " max |score|:", max(abs(grad(zhat, x))), "\n")
print(validate(fw, x))

# 95% profile likelihood interval for a (chi-square(1) calibration).
prof_dev <- function(la) {
  f <- function(q) nll(c(la, q), x)
  g <- function(q) grad(c(la, q), x)[2:3]
  best <- Inf
  for (s in list(zhat[2:3], log(c(1, median(x))), log(c(.3, 70)), log(c(.2, 90)))) {
    o <- optim(s, f, g, method = "BFGS", control = list(reltol = 1e-14, maxit = 5000))
    best <- min(best, o$value)
  }
  2 * (best - fw$value)
}
crit <- qchisq(.95, 1)
ci_a <- exp(c(uniroot(function(la) prof_dev(la) - crit, c(log(10), zhat[1]), tol = 1e-10)$root,
              uniroot(function(la) prof_dev(la) - crit, c(zhat[1], log(1e4)), tol = 1e-10)$root))
cat("95% profile interval for a:", ci_a, "\n")

# Test of H0: a = 1; the submodel depends only on tau = b * lambda.
tau0 <- length(x) / sum(1 / x)
ell0 <- length(x) * log(tau0) - 2 * sum(log(x)) - tau0 * sum(1 / x)
D0 <- max(0, 2 * (-fw$value - ell0))
cat("tau0:", tau0, " ell0:", ell0, " D:", D0, "\n")
# Parametric bootstrap under the null (Wilks' chi-square does not apply).
set.seed(20261106)
B0 <- 1000L; Dnull <- numeric(B0); st0 <- matrix(NA_real_, B0, 3)
for (j in seq_len(B0)) {
  x0 <- -tau0 / log(runif(length(x)))
  ts <- length(x0) / sum(1 / x0)
  ell0s <- length(x0) * log(ts) - 2 * sum(log(x0)) - ts * sum(1 / x0)
  fo <- fit(x0, zextra = log(c(1, 1, ts)))
  st0[j, ] <- validate(fo, x0)
  Dnull[j] <- if (is.null(fo)) NA_real_ else max(0, 2 * (-fo$value - ell0s))
}
cat("Monte Carlo p-value:", (1 + sum(Dnull >= D0, na.rm = TRUE)) / (1 + sum(is.finite(Dnull))), "\n")
cat("null exceedances:", sum(Dnull >= D0, na.rm = TRUE), " max:", max(Dnull, na.rm = TRUE),
    " validated:", sum(st0[, 1]), " bound:", sum(st0[, 2]), "\n")

# Parametric bootstrap at the unrestricted estimate.
set.seed(20261105)
B <- 1000L; bsim <- matrix(NA_real_, B, 3); bflag <- matrix(NA_real_, B, 3)
for (i in seq_len(B)) {
  xs <- quantile_egie(runif(length(x)), zhat)
  fo <- fit(xs, zextra = zhat)
  if (!is.null(fo)) bsim[i, ] <- exp(fo$par)
  bflag[i, ] <- validate(fo, xs)
}
v <- bflag[, 1] == 1
print(apply(cbind(bsim[v, , drop = FALSE], tau = bsim[v, 2] * bsim[v, 3]), 2,
            quantile, c(.025, .5, .975)))
cat("validated:", sum(v), " bound:", sum(bflag[, 2]), "\n")

# Factorial Monte Carlo: 4 values of a0 x 4 sample sizes x 1000 replicates.
set.seed(20261104)
AA <- c(1.02, 2, 20, 150); NN <- c(50, 100, 250, 500); R <- 1000L
res <- vector("list", length(AA) * length(NN)); k <- 0L
for (n in NN) for (a0 in AA) {
  ztrue <- log(c(a0, 1.5, 8)); out <- matrix(NA_real_, R, 7)
  for (i in seq_len(R)) {
    xs <- quantile_egie(runif(n), ztrue)
    fo <- fit(xs); s <- validate(fo, xs)
    est <- if (is.null(fo)) rep(NA_real_, 3) else exp(fo$par)
    cb <- ct <- NA_real_
    if (s["valid"] == 1) {           # Wald intervals on the log scale
      V <- solve(optimHess(fo$par, nll, gr = grad, y = xs))
      q <- qnorm(.975)
      cb <- as.numeric(abs(fo$par[2] - ztrue[2]) <= q * sqrt(V[2, 2]))
      se_t <- sqrt(V[2, 2] + V[3, 3] + 2 * V[2, 3])
      ct <- as.numeric(abs(sum(fo$par[2:3]) - sum(ztrue[2:3])) <= q * se_t)
    }
    out[i, ] <- c(est, s["valid"], s["bound"], cb, ct)
  }
  mare <- function(e, t) median(abs(e - t) / t, na.rm = TRUE)
  k <- k + 1L
  res[[k]] <- data.frame(n = n, a0 = a0, validated = sum(out[, 4]), bound = sum(out[, 5]),
    mare_a = mare(out[, 1], a0), mare_b = mare(out[, 2], 1.5), mare_lambda = mare(out[, 3], 8),
    mare_tau = mare(out[, 2] * out[, 3], 12),
    cov_b = mean(out[, 6], na.rm = TRUE), cov_tau = mean(out[, 7], na.rm = TRUE))
  print(res[[k]])
}
print(do.call(rbind, res))
\end{lstlisting}
\end{document}